\documentclass[aps,prd,amsfonts,amssymb, amsmath, showpacs, showkeys, a4paper, nofootinbib, superscriptaddress, 11pt, raggedbottom]{revtex4-2}

\usepackage{braket}
\usepackage{bm}
\usepackage{graphicx}
\usepackage{slashed}
\usepackage{subfig}
\usepackage{mathrsfs}
\usepackage{color}
\usepackage{mathtools}
\usepackage[normalem]{ulem}
\usepackage{simplewick}
\usepackage{float}

\newcommand{\kket}[1]{| #1 \rangle\!\rangle}
\newcommand{\bbra}[1]{\langle\!\langle #1 |}

\begin{document}

\title{\Large Time-dependent Fock state probabilities of decaying particles in finite and infinite volumes}

\author{Christian K\"{a}ding}
\email{christian.kaeding@tuwien.ac.at}
\affiliation{Atominstitut, Technische Universit\"at Wien, Stadionallee 2, 1020 Vienna, Austria}

\begin{abstract}
In this article, we employ a recently developed density matrix formalism to study the decay $\phi \to \varphi^2$ for two real scalar fields $\phi$ and $\varphi$ both in an infinite volume and in a finite volume with periodic boundary conditions (a ring). For simplicity, we restrict our discussion to $1+1$ dimensions. We derive the probabilities to observe the two-$\varphi$-particle Fock state at time $t$ both in the infinite and finite volume scenarios. Subsequently, we find that the time-evolution of the infinite volume decay probabilities shows the behavior expected for early times, namely, Zeno phases, offsets from the golden rule lines, and decreasing oscillations. This demonstrates that the density matrix formalism can properly capture this early-time dynamics. Further, we show that there exists a time-dependent crossover scale for the ring's circumference beyond which the finite volume system behaves like the infinite volume case. This crossover scale is related to the Heisenberg time of the two daughter particles, and, for degenerate volumes, intersects the degeneracy lines at the times after which the finite-volume probabilities exceed those of the infinite volume.
\end{abstract}

\keywords{Fock state probabilities; decaying particles; scalar fields; finite volumes}

\maketitle



\section{Introduction}

It is well-understood that boundary conditions affect the energy and momentum spectra of particles. For example, confining a particle to a finite spatial volume with periodic boundary conditions renders its momentum spectrum discrete in contrast to the infinite volume case, in which the spectrum is continuous. Restrictions to finite volumes can have actual physical consequences, for example, the Casimir effect \cite{Casimir:1948dh}, the dynamical Casimir effect \cite{Moore:1970tmc} or the Purcell effect \cite{purcell1946}. Seminal work on finite volume effects in theoretical particle physics and field theory has been done in Refs.~\cite{Luscher:1985dn,Luscher:1986pf,Luscher:1990ux,Luscher:1991cf,Lellouch:2000pv}. Furthermore, there have been theoretical discussions about finite volume effects in several areas of physics, for example, in quantum mechanics \cite{Takagi1992,Zhao:2021ahi}; in thermal field theory \cite{Meyer:2009kn}; in integrable quantum field theories \cite{Bazhanov:1996aq,Gromov:2008gj,Bajnok:2023bpj}; in quantum electrodynamics \cite{Davoudi:2018qpl}; and in cosmology \cite{Ai:2024taz,Alexandre:2024htk,Alexandre:2024gat}. In recent discussions, there has been a focus on three-particle scenarios in finite volumes; see, e.g., Refs.~\cite{Polejaeva:2012ut,Kreuzer:2012sr,Hansen:2015zga,Briceno:2017tce,Romero-Lopez:2019qrt,Blanton:2021mih}. There have also been novel studies on the dynamical Casimir effect, e.g., Refs.~\cite{GarciaMartin-Caro:2024qpk,Yu:2024ksv,Fosco:2024bqx, Fosco:2026ujn,Francisquez:2026gkv}, and Refs.~\cite{Barbado:2018qod,Barbado:2021wnn} introduced a method for computing the Bogoliubov transformation experienced by a confined quantum scalar field in a globally hyperbolic spacetime due to the changes in the geometry or the confining boundaries. Further examples of recent discussions about finite volumes in field theory and particle physics include Refs.~\cite{Briceno:2015tza,Juarez-Aubry:2020aoo,Guo2021,Klauder:2022gke,Shah:2025usp}.

In Ref.~\cite{Kading:2025azy}, it was studied how restrictions to finite volumes influence the Fock state probabilities for the decays of a real scalar field $\phi$ into $\varphi^2$ or $\varphi\chi\nu$, with the daughters being scalar fields as well. The second decay was used as a toy model for neutron decay. However, in Ref.~\cite{Kading:2025azy}, significant simplifications were made, for example, by approximating certain sums and integrals by only the energy-conserving terms. 

In the present article, we revisit the decay $\phi\to\varphi^2$ but restrict our discussion to a spacetime with $1+1$ dimensions. This simplifies our investigation, allowing us to circumvent the approximations made in Ref.~\cite{Kading:2025azy}. In this way, we gain new insights into the finite time-dependence of Fock state probabilities. In particular, we derive Fock state probabilities for infinite and finite volume (a ring) scenarios. We show that we can indeed derive the behavior expected at early times for the infinite volume probabilities. Subsequently, we discuss degeneracy of states in the finite volume case, show that there are parameter regimes for which infinite and finite volume probabilities differ, and find a crossover scale, associated with the circumference of the ring, beyond which the infinite and finite volume probabilities are approximately equal. Finally, we explain how this crossover scale corresponds to the Heisenberg time \cite{Baym1990,Zhang:2016nxa} of the system of two daughter particles.

For computing the time-dependent Fock state probabilities, we partly follow the discussions in Refs.~\cite{Burrage:2025xac,Kading:2025azy}. They are based on the path integral-based methods developed in Refs.~\cite{Burrage:2018pyg,Kading:2022jjl,Kading:2022hhc}, which in turn derive from the Schwinger-Keldysh formalism \cite{Schwinger,Keldysh} and thermo field dynamics \cite{Takahasi:1974zn,Arimitsu:1985ez,Arimitsu:1985xm, Khanna}. Ref.~\cite{Kading:2025cwg} provides a more compact overview of these methods, and they already found first applications in Refs.~\cite{Kading:2023mdk,Fahn:2024fgc,Kading:2024jqe}.

The article is structured as follows. In Sec.~\ref{sec:Fock}, we derive infinite and finite volume expressions for the probability of finding two $\varphi$-particles at time $t$. Subsequently, we quantitatively discuss these expressions in Sec.~\ref{sec:Quantitative}. Finally, in Sec.~\ref{sec:Conclusion}, we draw our conclusions.


\section{Fock state probabilities}
\label{sec:Fock}

Before deriving expressions for the Fock state probabilities, we shortly discuss essential differences between the infinite and finite volume cases in $1+1$ dimensions. In an infinite volume, a real scalar field operator on a Schwinger-Keldysh closed time path \cite{Schwinger,Keldysh} is given by
\begin{eqnarray}
\label{eq:FieldOperInf}
    \hat{\phi}^\pm_x &=& \int d\Pi^\phi_k
\left[ 
\hat{a}^\pm_k e^{\pm\mathrm{i}(kx^1-E^\phi_k x^0)} 
+
\hat{a}^{\pm\dagger}_k e^{\mp\mathrm{i}(kx^1-E^\phi_k x^0)}
\right]~,
\end{eqnarray}
where $+$ and $-$ label the respective branch of the closed time path, $E^\phi_k = \sqrt{k^2 + M^2}$ is the on-shell energy of a $\phi$-particle with momentum $k$ and mass $M$, and
\begin{eqnarray}
    d\Pi^\phi_k &:=& \frac{dk }{4\pi E^\phi_k}~.
\end{eqnarray}
Since scalar fields in $1+1$ dimensions are dimensionless, so are the creation and annihilation operators that fulfill
\begin{eqnarray}
\label{eq:commutatorinfinite}
    \left[\hat{a}^\pm_k, \hat{a}^{\pm\dagger}_{k'}\right] &=&  4\pi E^\phi_k \delta(k-k')~. 
\end{eqnarray}
Restricting the spatial volume to a finite value $\ell$ and assuming periodic boundary conditions, i.e., considering a ring with circumference $\ell$, we apply 
\begin{eqnarray}
     \int \frac{dk }{2\pi} \to  \frac{1}{\ell}\sum_k
\end{eqnarray}
and must now work with a discrete momentum spectrum defined by $k = \frac{2\pi}{\ell}n$, $n\in\mathbb{Z}$. In this finite volume case, we have 
\begin{eqnarray}
\label{eq:FieldOperFin}
    \hat{\phi}^\pm_x &=& \frac{1}{\ell}\sum_k\frac{1}{  2 E_k^\phi} 
\left[ 
\hat{a}^\pm_k e^{\pm\mathrm{i}(kx^1-E_k^\phi x^0)} 
+
\hat{a}^{\pm\dagger}_k e^{\mp\mathrm{i}(kx^1-E_k^\phi x^0)}
\right]
\end{eqnarray}
and 
\begin{eqnarray}
\label{eq:commutatorfinite}
    \left[\hat{a}^\pm_k, \hat{a}^{\pm\dagger}_{k'}\right] &=&  2 E^\phi_k \ell \delta_{k,k'}~, 
\end{eqnarray}
where $\delta_{k,k'}$ is a Kronecker delta. Integrals over the full spatial volume give 
\begin{eqnarray}
\label{eq:AppXint}
    \int_{-\ell/2}^{\ell/2} dx \,e^{\mathrm{i}(k - k')x} &=&  \ell \delta_{k,k'} \xrightarrow[\ell \to \infty]{} 2\pi \delta(k-k')~.
\end{eqnarray}

In the particular physical scenario that we consider, we have two real scalar fields $\phi$ and $\varphi$ that have free actions 
\begin{eqnarray}
\label{eq:phivarphiac}
    S_\phi[\phi] &=& \int_x \left[-\frac{1}{2}(\partial \phi)^2-\frac{1}{2}M^2\phi^2\right]  ~,~~~
      S_\varphi[\varphi] =\int_x \left[-\frac{1}{2}(\partial \varphi)^2-\frac{1}{2}m^2\varphi^2\right]
\end{eqnarray}
and interact via an interaction action
\begin{eqnarray}
\label{eq:Action12}
S_{\text{int}}[\phi;\varphi] 
    &=&
    \int_{x\in\Omega_{t,\ell}} 
    \left[-\alpha M^2 \phi\varphi^2\right] ~,
\end{eqnarray}
where $\Omega_{t,\ell} := [0,t]\times [-\ell/2,\ell/2]$ (including the limit $\ell \to \infty$), the coupling constant is given by $\alpha := \mathcal{M}/M$ with $\mathcal{M}<M$, and 
\begin{eqnarray}
    \int_x &:=& \int d^2x~.
\end{eqnarray}
Consequently, the total action is given by $S[\phi;\varphi] =S_\phi[\phi]  + S_\varphi[\varphi] + S_{\text{int}}[\phi;\varphi] $. 

We are now interested in the decay $\phi \to \varphi^2$ and want to find expressions for the probabilities $P^\infty(t)$ and $P^\ell(t)$ of observing two $\varphi$-particles at time $t$ in an infinite and finite volume (with periodic boundary conditions), respectively. For this purpose, we follow Ref.~\cite{Burrage:2025xac} and use that such a probability is given by 
\begin{eqnarray}
    P^{\infty/\ell} &=& \mathrm{Tr}[\hat{\mathcal{P}}_{2\varphi} \hat{\rho}^{\infty/\ell}(t)]~,
\end{eqnarray}
where $\hat{\mathcal{P}}_{2\varphi}$ is the projector into the zero $\phi$- and two $\varphi$-particles subspace and 
$\hat{\rho}^{\infty/\ell}(t)$ is the density operator describing the dynamics of the total system at time $t$. Consequently, we have (see also Ref.~\cite{Kading:2025azy})
\begin{eqnarray}
\label{eq:GenProbs}
    P^\infty(t) &=&  \frac{1}{2} \int d\Pi^\varphi_{p} d\Pi^\varphi_{k} 
\rho^\infty_{2\varphi}(p, k|p,k|t)
~,~~~
P^\ell(t) =  \frac{1}{8\ell^2} \sum_{p,k}
\frac{1}{E^\varphi_pE^\varphi_k}
\rho^\ell_{2\varphi}(p, k|p,k|t)~,
\end{eqnarray}
where $\rho^{\ell}_{2\varphi} \xrightarrow[\ell \to \infty]{} \rho^{\infty}_{2\varphi}$ are the density matrix elements corresponding to zero $\phi$-particles and two $\varphi$-particles.

This implies that our next step is to find these density matrix elements. For this purpose, we employ the method developed in Ref.~\cite{Kading:2022hhc} and start from the interaction picture quantum Liouville equation for the density operator:
\begin{eqnarray}
\label{Eqn:Liouville}
\frac{\partial}{\partial t} \hat{\rho}^{\ell}(t) &=& -\mathrm{i}[\hat{H}(t),\hat{\rho}^{\ell}(t)]~,
\end{eqnarray}
where $\hat{H}(t)$ is the Hamiltonian describing all interactions in the total system consisting of the fields $\phi$ and $\varphi$. While Eq.~(\ref{Eqn:Liouville}) has the general solution 
\begin{eqnarray}
\label{eqn:SPS2}
\hat{\rho}^{\ell}(t) &=& (\mathrm{T} e^{-\mathrm{i}\int^t_0 dt' \hat{H}(t')})\hat{\rho}^{\ell}(0)(\tilde{\mathrm{T}} e^{\mathrm{i}\int^t_0 dt' \hat{H}(t')})~, 
\end{eqnarray}
where $\mathrm{T}$ denotes time-ordering and $\tilde{\mathrm{T}}$ anti-time-ordering, it can also be rewritten in a Schr\"odinger-like form within the framework of thermo field dynamics (TFD) \cite{Takahasi:1974zn,Arimitsu:1985ez,Arimitsu:1985xm, Khanna}, which is then solved by
\begin{eqnarray}\label{eq:SolutionTFD}
\hat{\rho}^{\ell,+}(t)\kket{1} &=& \text{T} \exp\left\{{-\mathrm{i}\int\limits_{0}^t\widehat{H}(t')dt'}\right\}\hat{\rho}^{\ell,+}(0)\kket{1}~.
\end{eqnarray}
TFD is set in a doubled Hilbert space $\widehat{\mathcal{H}} := \mathcal{H}^+ \otimes \mathcal{H}^-$, where each of the two single Hilbert spaces corresponds to one of the two branches of the Schwinger-Keldysh closed time path. Operators acting on $\widehat{\mathcal{H}}$ are either labeled with $+$ or $-$, which defines
\begin{eqnarray}
\hat{\mathcal{O}}^+ &:=& \hat{\mathcal{O}} \otimes \hat{\mathbb{I}}~~,~~
\hat{\mathcal{O}}^- := \hat{\mathbb{I}} \otimes \hat{\mathcal{O}}^\mathcal{T}~,
\end{eqnarray}
where $\mathcal{T}$ stands for time-reversal. The Hamiltonian in Eq.~(\ref{eq:SolutionTFD}) is defined as $\widehat{H}(t) := \hat{H}(t) \otimes \mathbb{I} - \mathbb{I} \otimes \hat{H}(t)$. Denoting the $\phi$-vacuum state by $\ket{}_\phi$, we introduce a TFD vacuum state $\kket{0}_\phi := \ket{}_\phi \otimes \ket{}_\phi$. After also introducing a $\varphi$-vacuum state, we can define $\kket{0} := \kket{0}_{\phi}  \kket{0}_{\varphi}$. Creators acting on the $\phi$-vacuum give 
\begin{eqnarray}
\hat{a}^{+\dagger}_k \kket{0}_\phi &=& \ket{k}_\phi \otimes \ket{}_\phi \,=:\, \kket{k_+}_\phi
~,~~~
\hat{a}^{-\dagger}_k \kket{0}_\phi \,=\, \ket{}_\phi\otimes \ket{k}_\phi \,=:\, \kket{k_-}_\phi~,
\end{eqnarray}
while the annihilators lead to
\begin{eqnarray}
\hat{a}^{\pm}_k \kket{p_+,p_-}_\phi \,=\, 2 E^\phi_k \ell \delta_{p,k} \kket{p_\mp}_\phi
\xrightarrow[\ell \to \infty]{} 4\pi E^\phi_k \delta(p-k)\kket{p_\mp}_\phi
~.
\end{eqnarray}
We denote creators and annihilators for $\varphi$ by $\hat{b}^\dagger$ and $\hat{b}$, respectively. Having introduced all this, we can now define the state in Eq.~(\ref{eq:SolutionTFD}) as
\begin{eqnarray}
    \kket{1} &:=& \kket{1}_\phi  \kket{1}_\varphi~,
\end{eqnarray}
where 
\begin{eqnarray}
\kket{1}_\phi &:=& \kket{0}_\phi +  \sum_{k}\frac{1}{2\ell E^\phi_k} \kket{k_+,k_-}_\phi
+ \frac{1}{2!}\sum_{k k'}
\frac{1}{4 \ell^2 E^\phi_k E^\phi_{k'}}
\kket{k_+,{k'}_+,k_-,{k'}_-}_\phi+...
\nonumber
\\
&\xrightarrow[\ell \to \infty]{}&
\kket{0}_\phi + \int d\Pi^\phi_{k} \kket{k_+,k_-}_\phi + \frac{1}{2!}\int d\Pi^\phi_{k} d\Pi^\phi_{{k'}}\kket{k_+,{k'}_+,k_-,{k'}_-}_\phi+...
~~~,
\end{eqnarray}
and $\kket{1}_\varphi$ is defined similarly. This state is picture-independent \cite{Kading:2022jjl} and is used to take traces over operators, i.e., 
\begin{eqnarray}
   \text{Tr} \hat{\mathcal{O}} = \bbra{1} \hat{\mathcal{O}}^+ \kket{1} ~.
\end{eqnarray}
In order to find an expression for $\rho^{\ell}_{2\varphi}$, we project the density operator into the subspace of two $\varphi$-particles. This means that we write
\begin{eqnarray}
\label{eq:reddensproj}
    \rho^{\ell}_{2\varphi}(p, k|p',k'|t) 
&=&
\text{Tr} \left[\ket{;t}_\phi \ket{p', k';t}_\varphi \bra{;t}_\phi\bra{p, k;t}_\varphi \hat{\rho}^{\ell}(t) \right]
\nonumber
\\
&=&
\bbra{1} \left(\ket{;t}_\phi \ket{p', k';t}_\varphi \bra{;t}_\phi\bra{p, k;t}_\varphi \otimes \hat{\mathbb{I}}\right) \hat{\rho}^{\ell,+}(t)\kket{1}~.
\end{eqnarray}
Clearly, we can now substitute Eq.~(\ref{eq:SolutionTFD}) into Eq.~(\ref{eq:reddensproj}). In order to continue our computation, we replace the Hamiltonian by an action operator derived from the action in Eq.~(\ref{eq:Action12}):
\begin{eqnarray}
 \widehat{H}(t) 
 &=& 
 -\frac{d}{dt}\widehat{S}_{\text{int}}(t)   
 \,=\,
\alpha M^2\frac{d}{dt}\int_{z}  
 \left[ 
    \hat{\phi}^+_z(\hat{\varphi}^+_z)^2  - \hat{\phi}^-_z(\hat{\varphi}^-_z)^2
 \right]~.
\end{eqnarray}
Note that, for the interaction we consider, we indeed need to use the total $t$-derivative when translating from the Hamiltonian to the action; see Refs.~\cite{Kading:2022jjl} or \cite{Kading:2025cwg} for a proof.
After expanding the resulting expression up to second order in the coupling constant $\alpha$, we obtain
\begin{eqnarray}
\label{eq:DensApp}
\rho^{\ell}_{2\varphi}(p, k|p',k'|t) 
&\approx&
- \frac{\alpha^2}{2}M^4
\bbra{0}_\phi\bbra{p_+,k_+, p'_-,k'_-;t}_\varphi
 \sum\limits_{a,b=\pm} ab \int_{zz'} \hat{\phi}_z^a\hat{\phi}_{z'}^b(\hat{\varphi}_z^a)^2(\hat{\varphi}_{z'}^b)^2
\hat{\rho}^{\ell,+}(0) |1\rangle\rangle~.~~~~~~
\end{eqnarray}
We are interested in the decay of one $\phi$-particle into two $\varphi$-particles. For this reason, we assume that at the initial time $0$, there was only a single particle $\phi$ with no correlations to other Fock subspaces, so that only the density matrix elements $\rho_\phi^{\ell}(q|q'|0)$ were non-vanishing at that time. As a consequence, Eq.~(\ref{eq:DensApp}) can be expressed as
\begin{eqnarray}
\label{eq:intermedstep1}
\rho^{\ell}_{2\varphi}(p, k|p',k'|t) 
&\approx&
- \frac{\alpha^2}{2 \ell^2}M^4
\bbra{0}_\phi\bbra{p_+,k_+, p'_-,k'_-;t}_\varphi
 \sum\limits_{a,b=\pm} ab \int_{zz'} \hat{\phi}_z^a\hat{\phi}_{z'}^b(\hat{\varphi}_z^a)^2(\hat{\varphi}_{z'}^b)^2
 \nonumber
 \\
 &&
 ~~~~~~~~~~~~~~
 \times
\sum_{q q'}\frac{1}{  4 E_q^\phi E_{q'}^\phi} 
\rho_\phi^{\ell}(q|q'|0) 
\kket{q_+,q'_-;0}_\phi\kket{0}_\varphi
\nonumber
\\
&\xrightarrow[\ell \to \infty]{}&
- \frac{\alpha^2}{2}M^4
\bbra{0}_\phi\bbra{p_+,k_+, p'_-,k'_-;t}_\varphi
 \sum\limits_{a,b=\pm} ab \int_{zz'} \hat{\phi}_z^a\hat{\phi}_{z'}^b(\hat{\varphi}_z^a)^2(\hat{\varphi}_{z'}^b)^2
 \nonumber
 \\
 &&
 ~~~~~~~~~~~~~~
 \times
 \int d\Pi^\phi_q d\Pi^\phi_{q'}
\rho_\phi^{\infty}(q|q'|0) 
\kket{q_+,q'_-;0}_\phi\kket{0}_\varphi
~.~~~~~~
\end{eqnarray}
Note that, at this point, we have first encountered a situation in which we have to distinguish between the finite and infinite volume cases. However, knowing from Ref.~\cite{Kading:2025azy} that, at tree-level, we should expect both cases to essentially lead to the same expressions for the density matrix elements, we will from now on work only with the finite volume case. Whenever needed, the infinite volume limit can be taken as in Eq.~(\ref{eq:intermedstep1}). As our next step, we pull out the creation and annihilation operators in Eq.~(\ref{eq:intermedstep1}). Doing so, leaves us with a transition amplitude between the TFD vacuum states:
\begin{eqnarray}
\label{eq:transition}
\rho^{\ell}_{2\varphi}(p, k|p',k'|t) 
&\approx&
- \frac{\alpha^2}{2\ell^2}M^4
\langle\langle 0| \hat{b}^+_p(t)\hat{b}^+_k(t) \hat{b}^-_{p'}(t)\hat{b}^-_{k'}(t)
 \sum\limits_{a,b=\pm} ab \int_{zz'} \hat{\phi}_z^a\hat{\phi}_{z'}^b(\hat{\varphi}_z^a)^2(\hat{\varphi}_{z'}^b)^2
 \nonumber
 \\
 &&
 ~~~~~~~~~~~~~~
 \times
\sum_{q q'}\frac{1}{  4 E_q^\phi E_{q'}^\phi} 
\rho_\phi^{\ell}(q|q'|0) 
\hat{a}^{+\dagger}_q(0)\hat{a}^{-\dagger}_{q'}(0)
|0\rangle\rangle~.~~~~~~
\end{eqnarray}
Before translating this expression into path integrals, we rewrite the creation and annihilation operators in terms of field operators. For $\phi$, we have  
\begin{eqnarray}
\hat{a}^+_{p}(t) &=& +\mathrm{i}\int dx^1 e^{-\mathrm{i}px^1}\partial_{t,E^\phi_{p}}\hat{\phi}^+(t,x^1)~,~~~~
\hat{a}^{+\dagger}_{p}(t) = -\mathrm{i}\int dx^1 e^{+\mathrm{i}px^1} \partial_{t,E^\phi_{p}}^*\hat{\phi}^+(t,x^1)~,
\nonumber
\\
\hat{a}^-_{p}(t) &=& -\mathrm{i}\int dx^1 e^{+\mathrm{i}px^1}\partial_{t,E^\phi_{p}}^*\hat{\phi}^-(t,x^1)~,~~~
\hat{a}^{-\dag}_{p}(t) = +\mathrm{i}\int dx^1 e^{-\mathrm{i}px^1}\partial_{t,E^\phi_{p}}\hat{\phi}^{-}(t,x^1)~,
\end{eqnarray}
where $\partial_{t,E^\phi_{p}} := \overset{\rightarrow}{\partial}_t - \mathrm{i}E^\phi_{p}$. Of course we have similar expressions for the operators associated with the field $\varphi$. Since TFD can be interpreted as an algebraic version of the Schwinger-Keldysh formalism, we can rewrite Eq.~(\ref{eq:transition}) in terms of path integrals over a closed time path, so that we find
\begin{eqnarray}
\label{eq:pathintegrals}
\rho^{\ell}_{2\varphi}(p, k|p',k'|t) 
&\approx&  
- \frac{\alpha^2}{2\ell^2}M^4
\lim_{\substack{x^{0(')}_{(1),(2)}\,\to\, t^{+}\\y^{0(')}\,\to\, 0^-}}
\sum_{q q'}\frac{1}{  4 E_q^\phi E_{q'}^\phi} 
\rho_\phi^{\ell}(q|q'|0) 
\nonumber
\\
&&\,\,\,\,\,\,
\times
\int
dx^1_{(1)} dx^{1'}_{(1)} dx^1_{(2)} dx^{1'}_{(2)} dy^1 dy^{1'}
e^{-\mathrm{i}(px^1_{(1)} + kx^1_{(2)} - p'x^{1'}_{(1)} - k'x^{1'}_{(2)})+\mathrm{i}(qy^1-q'y^{1'})}
\nonumber
\\
&&\,\,\,\,\,\,
\times
\partial_{x_{(1)}^0,E^\varphi_{p}}\partial_{x_{(1)}^{0'},E^\varphi_{p'}}^*\partial_{x^0_{(2)},E^\varphi_{k}}\partial_{x^{0'}_{(2)},E^\varphi_{k'}}^*\partial_{y^0,E^\phi_{q}}^*
\partial_{y^{0'},E^\phi_{q'}}
\nonumber
\\
&&\,\,\,\,\,\,
\times
\int\mathcal{D}\phi^{\pm}\mathcal{D}\varphi^{\pm} e^{\mathrm{i}\widehat{S}_{\phi}[\phi]+\mathrm{i}\widehat{S}_{\varphi}[\varphi]}\varphi^+_{x_{(1)}}\varphi^-_{x'_{(1)}}\varphi^+_{x_{(2)}}\varphi^-_{x'_{(2)}}
\nonumber
\\
&&\,\,\,\,\,\,
\times
 \sum\limits_{a,b=\pm} ab \int_{zz'} \phi_z^a\phi_{z'}^b(\varphi_z^a)^2(\varphi_{z'}^b)^2
 \phi^+_{y}\phi^-_{y'}~.
\end{eqnarray}
The limits for the time coordinates were introduced in order to ensure the correct time-ordering. For evaluating the path integrals in Eq.~(\ref{eq:pathintegrals}), we make use of Wick's theorem \cite{Wick}. While doing so, we are only allowed to contract fields with each other that belong to the same branch of the closed time path, i.e., only contractions of two $+$-labeled or two $-$-labeled fields are possible \cite{Kading:2022jjl}. Therefore, we obtain expressions in terms of Feynman ($\textrm{F}$) and Dyson ($\mathrm{D}$) propagators,  
\begin{eqnarray}
 D^\mathrm{F}_{xy} &=& - \frac{\mathrm{i}}{\ell}\sum_k\int \frac{dk^0}{2\pi} \frac{e^{\mathrm{i}[k (x^1-y^1) - k^0(x^0-y^0)]}}{-(k^0)^2+k^2+M^2-\mathrm{i}\epsilon}
 ~,~~~
 D^\mathrm{D}_{xy} = \frac{\mathrm{i}}{\ell}\sum_k\int \frac{dk^0}{2\pi} \frac{e^{\mathrm{i}[k (x^1-y^1) - k^0(x^0-y^0)]}}{-(k^0)^2+k^2+M^2+\mathrm{i}\epsilon}\,\,\,,~~~~~
\\
 \Delta^\mathrm{F}_{xy} &=& - \frac{\mathrm{i}}{\ell}\sum_k\int \frac{dk^0}{2\pi} \frac{e^{\mathrm{i}[k (x^1-y^1) - k^0(x^0-y^0)]}}{-(k^0)^2+k^2+m^2-\mathrm{i}\epsilon}
 ~,~~~
\Delta^\mathrm{D}_{xy} =  \frac{\mathrm{i}}{\ell}\sum_k\int \frac{dk^0}{2\pi} \frac{e^{\mathrm{i}[k (x^1-y^1) - k^0(x^0-y^0)]}}{-(k^0)^2+k^2+m^2+\mathrm{i}\epsilon}
~,~~~
\end{eqnarray}
for $\phi$ and $\varphi$, respectively. When evaluating the path integrals in Eq.~(\ref{eq:pathintegrals}), we will encounter a number of unphysical terms corresponding to disconnected bubble diagrams. We will ignore those terms and only keep the physical one, so that we obtain
\begin{eqnarray}\label{eq:12Prop}
\rho^{\ell}_{2\varphi}(p, k|p',k'|t) 
&\approx&
\frac{\alpha^2}{\ell^2} M^4\lim_{\substack{x^{0(')}_{(1),(2)}\,\to\, t^{+}\\y^{0(')}\,\to\, 0^-}}
\sum_{q q'}\frac{1}{   E_q^\phi E_{q'}^\phi} 
\rho_\phi^{\ell}(q|q'|0) 
\nonumber
\\
&&\,\,\,\,\,\,
\times
\int
dx^1_{(1)} dx^{1'}_{(1)} dx^1_{(2)} dx^{1'}_{(2)} dy^1 dy^{1'}
e^{-\mathrm{i}(px^1_{(1)} + kx^1_{(2)} - p'x^{1'}_{(1)} - k'x^{1'}_{(2)})+\mathrm{i}(qy^1-q'y^{1'})}
\nonumber
\\
&&\,\,\,\,\,\,
\times
\partial_{x_{(1)}^0,E^\varphi_{p}}\partial_{x_{(1)}^{0'},E^\varphi_{p'}}^*\partial_{x^0_{(2)},E^\varphi_{k}}\partial_{x^{0'}_{(2)},E^\varphi_{k'}}^*\partial_{y^0,E^\phi_{q}}^*
\partial_{y^{0'},E^\phi_{q'}}
\nonumber
\\
&&\,\,\,\,\,\,
\times
\int_{zz'} D_{zy}^\mathrm{F} D_{z'y'}^\mathrm{D}  \Delta^{\rm F}_{x_{(1)}z}\Delta^{\rm F}_{x_{(2)}z}  
\Delta^{\rm D}_{x_{(1)}'z'}\Delta^{\rm D}_{x_{(2)}'z'}  
~.
\end{eqnarray}
After substituting the expressions for the propagators, the sums in Eq.~(\ref{eq:12Prop}) can be dealt with by employing Eq.~(\ref{eq:AppXint}), while the integrals over the zeroth momentum components are evaluated with Cauchy's integral formula; see also App.~D in Ref.~\cite{Kading:2019vyb} for a more detailed guideline. Finally, we find
\begin{eqnarray}
\label{eq:FinalDensity}
    \rho^{\ell}_{2\varphi}(p, k|p',k'|t) 
&\approx&
 \frac{\alpha^2 M^4 \rho_\phi^{\ell}(p+k|p'+k'|0)  }{ E^\phi_{p+k}E^\phi_{p'+k'}(E^\phi_{p+k}-E^\varphi_p - E^\varphi_k)(E^\phi_{p'+k'}-E^\varphi_{p'} - E^\varphi_{k'})}
 \nonumber
\\
&&
\times
\bigg[  
e^{-\mathrm{i}(E^\varphi_{p} + E^\varphi_{k})t}
-
e^{-\mathrm{i}E^\phi_{p+k}t}
\bigg]
\bigg[  
e^{\mathrm{i}(E^\varphi_{p'} + E^\varphi_{k'})t}
-
e^{\mathrm{i}E^\phi_{p'+k'}t}
\bigg]
~,
\end{eqnarray}
where we can see that the density matrices in the finite and infinite cases coincide at tree level, which is in concordance with Ref.~\cite{Kading:2025azy}. 

We choose to work in the rest frame of the initial $\phi$-particle, so that, for the diagonal elements required in Eq.~(\ref{eq:GenProbs}),
\begin{eqnarray}
\label{eq:initial}
 \rho_\phi^{\ell}(p+k|p+k|0) &=& 2 M \ell \delta_{p,-k}
 \xrightarrow[\ell \to \infty]{}
 4\pi M \delta(p+k)~.
\end{eqnarray}
Substituting Eqs.~(\ref{eq:FinalDensity}) and (\ref{eq:initial}) into Eq.~(\ref{eq:GenProbs}) leads us to
\begin{eqnarray}
\label{eq:FinalProbsInf}
P^\infty(t)
&\approx&  
 \frac{\alpha^2 M^3}{4} \int\limits_{-\infty}^\infty \frac{dp}{2\pi  }   
\frac{\sin^2\left[  (E^\varphi_p  - M/2) t \right] }{(E^\varphi_p)^2(E^\varphi_p  - M/2)^2}
~,
\\
\label{eq:FinalProbsFin}
P^\ell(t) 
&\approx&  
\frac{\alpha^2 M^3 }{4} 
\frac{1}{\ell}\sum_{n\in\mathbb{Z}}
\frac{\sin^2\left[  (E^\varphi_p  - M/2) t \right] }{(E^\varphi_p)^2(E^\varphi_p  - M/2)^2}  ~,
\end{eqnarray}
where $p= 2\pi n/\ell$. Here, we see that the probabilities in Eqs.~(\ref{eq:FinalProbsInf}) and (\ref{eq:FinalProbsFin}) agree in the infinite volume limit but it is conceivable that they may differ for finite values of $\ell$. This will be explored more in the quantitative discussion in the next section.

\section{Quantitative discussion}
\label{sec:Quantitative}

Having derived explicit expressions for the probabilities of finding two $\varphi$-particles at time $t$ in infinite and finite volumes, we will now quantitatively discuss Eqs.~(\ref{eq:FinalProbsInf}) and (\ref{eq:FinalProbsFin}). Since a probability is a dimensionless quantity, it is useful for our purposes to formulate Eq.~(\ref{eq:FinalProbsInf}) purely in terms of other dimensionless quantities. Hence, we introduce $\mathfrak{p} := p/M$, $\mathfrak{m} := m/M$, and $\mathfrak{t} := M t$. Consequently, we can write 
\begin{eqnarray}
\label{eq:DlessInf}
P^\infty(\mathfrak{t})
&=&  
 \frac{\alpha^2}{8\pi} \int\limits_{-\infty}^\infty d\mathfrak{p} 
\frac{ \sin^2\left[\Big(E^\varphi_\mathfrak{p}- \frac{1}{2}\Big)\mathfrak{t}\right] }{(E^\varphi_\mathfrak{p})^2\left( E^\varphi_\mathfrak{p}- \frac{1}{2} \right)^2}~,
\end{eqnarray}
where $E^\varphi_\mathfrak{p} =\sqrt{\mathfrak{p}^2+ \mathfrak{m}^2}$. Similarly, we express Eq.~(\ref{eq:FinalProbsFin}) in terms of dimensionless quantities by introducing $\mathfrak{l} := M \ell$, so that
\begin{eqnarray}
\label{eq:DlessFin}
P^\mathfrak{l}(\mathfrak{t}) 
&=&  
\frac{\alpha^2 }{4\mathfrak{l}} 
  \sum_{n \in \mathbb{Z}}
\frac{ \sin^2\left[\Big(E^\varphi_\mathfrak{p}- \frac{1}{2}\Big)\mathfrak{t}\right] }{(E^\varphi_\mathfrak{p})^2\left( E^\varphi_\mathfrak{p}- \frac{1}{2} \right)^2}~,
\end{eqnarray}
where $\mathfrak{p} = 2\pi n/ \mathfrak{l}$.

From Eq.~(\ref{eq:DlessInf}), we can directly derive the decay rate $\Gamma$ given by Fermi's golden rule by taking the infinite time limit \cite{Debierre:2020rno}:
\begin{eqnarray}\label{eq:goldenrule}
\lim_{\mathfrak{t}\to\infty}P^\infty(\mathfrak{t})
&=&  
 \frac{\alpha^2}{8} \int\limits_{-\infty}^\infty d\mathfrak{p} 
\frac{ \mathfrak{t} }{(E^\varphi_\mathfrak{p})^2}
\delta\left( E^\varphi_\mathfrak{p}- \frac{1}{2} \right)
\nonumber
\\
&=&
\frac{\alpha^2}{8} \int\limits_{-\infty}^\infty d\mathfrak{p} 
\frac{ \mathfrak{t} }{(E^\varphi_\mathfrak{p})^2}
\frac{\delta(\mathfrak{p}+\bar{\mathfrak{p}}) + \delta(\mathfrak{p}-\bar{\mathfrak{p}})}{2\bar{\mathfrak{p}}}
\nonumber
\\
&=& \frac{\alpha^2}{2} \frac{\mathfrak{t}}{\bar{\mathfrak{p}}} ~=:~ \Gamma \mathfrak{t}
~,
\end{eqnarray}
where $\bar{\mathfrak{p}} := \sqrt{1/4 - \mathfrak{m}^2}$ is the momentum corresponding to energy conservation, $\Gamma$ is given in units of $M$, and we used \cite{Pitschmann:2025AKT, Lorek:2019ooj}
\begin{eqnarray}
    \lim_{a\to \infty} \frac{1}{\pi} \frac{\sin^2(ax)}{ax^2} &=& \delta(x)~.
\end{eqnarray}

\begin{figure}[H]
\begin{center}
\includegraphics[scale=0.65]{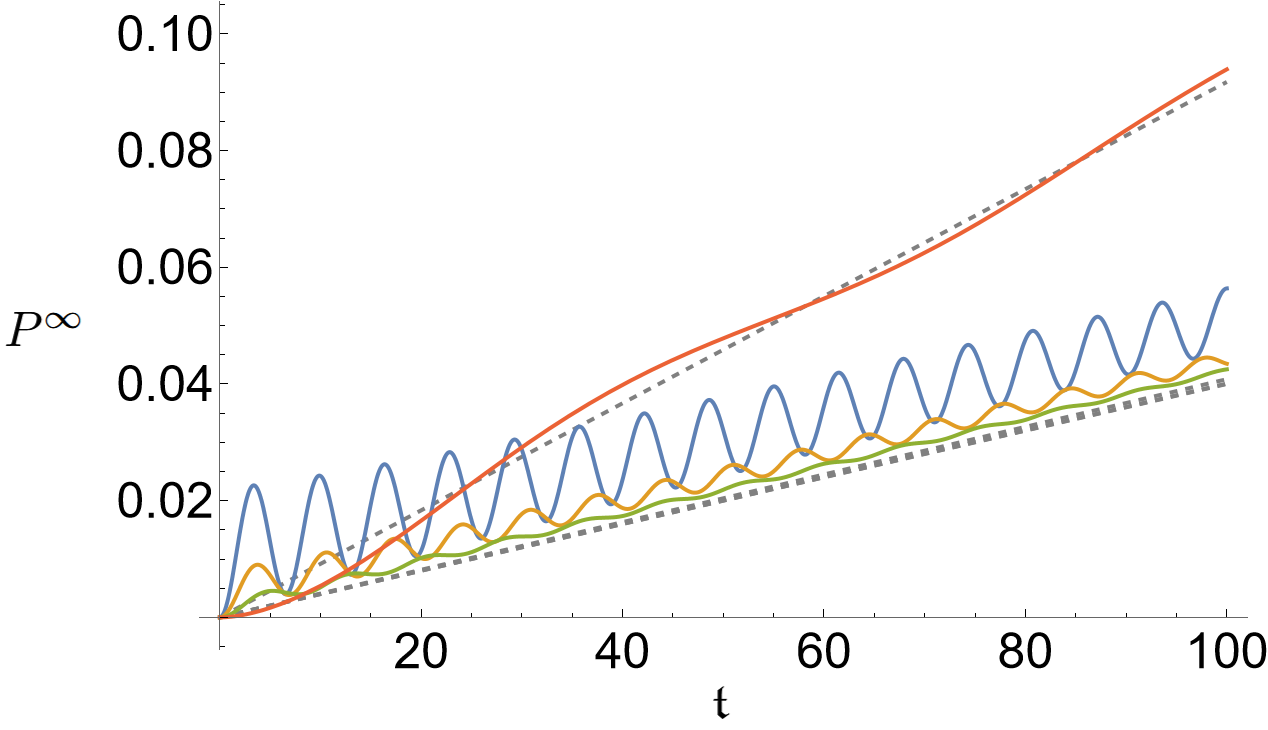}
\caption{Plot of the probability $P^\infty$ from Eq.~(\ref{eq:DlessInf}) over $\mathfrak{t}$ for $\alpha =0.02$ and for different values of the daughter particle mass; blue: $\mathfrak{m}=0.01$, orange: $\mathfrak{m}=0.03$, green: $\mathfrak{m}=0.10$, red: $\mathfrak{m}=0.45$; the gray dotted lines are the associated golden rule lines that follow from Eq.~(\ref{eq:goldenrule}).}
\label{fig:Infinite}
\end{center}
\end{figure}
In Fig.~\ref{fig:Infinite}, we plot the probability $P^\infty$ over $\mathfrak{t}$ for selected values of $\mathfrak{m}$, for $\alpha = 0.02$ and for the expression from Eq.~(\ref{eq:DlessInf}). We restrict the plots to $P^\infty \leq 0.1$ in order to avoid regimes in which terms beyond tree-level would be expected to become significant. For each plot, following Eq.~(\ref{eq:goldenrule}), we also show its corresponding golden rule line (dotted, in gray). The line for $\mathfrak{m} = 0.45$ is distinct, while the lines for the other three mass values are so closely together that they are almost visually indistinguishable at the scale used for our plots. Given that the plots for $\mathfrak{m} = 0.01$, $\mathfrak{m} = 0.03$ and $\mathfrak{m} = 0.10$ are clearly rather different but their golden rule lines are so closely together, this demonstrates how strongly Fermi's golden rule can deviate from the actual finite time behavior at early times. Generally, the plots in Fig.~\ref{fig:Infinite} show the behaviors that we would expect to see: at very early times, we observe the Zeno phase, i.e., a period during which the decay probabilities evolve quadratically \cite{Fonda:1978dk}; we see that the probabilities are shifted by constant offsets from their golden rule lines \cite{Boyanovsky:2018swn}; and the probabilities show oscillations that decrease over time \cite{Peshkin:2014jdw}. Consequently, we showed that the formalism from Ref.~\cite{Kading:2022hhc} reproduces the expected behavior in the infinite volume case.

Next, we add the finite volume scenario to our discussion. The integrand or summand in Eq.~(\ref{eq:DlessInf}) or (\ref{eq:DlessFin}), respectively, contains a squared sinc-function, i.e., 
\begin{eqnarray}
    \frac{ \sin^2\left[\Big(E^\varphi_\mathfrak{p}- \frac{1}{2}\Big)\mathfrak{t}\right] }{\left( E^\varphi_\mathfrak{p}- \frac{1}{2} \right)^2}
    &=&  \text{sinc}^2\left[\Big(E^\varphi_\mathfrak{p}- \frac{1}{2}\Big)\mathfrak{t}\right] \mathfrak{t}^2
    ~.
\end{eqnarray}
This function has its maxima at $\pm\bar{\mathfrak{p}}$. In the infinite volume case, the integration range always contains these momenta. However, in the finite volume case, there is only a summand corresponding to $\bar{\mathfrak{p}}$ if the volume $\mathfrak{l}$ takes on one of these values:
\begin{eqnarray}
    \mathfrak{l}_N &=& \frac{2\pi N}{\bar{\mathfrak{p}}}~,~~N = |n|~,~~N \in \mathbb{N}~.
\end{eqnarray}
For $\mathfrak{l} = \mathfrak{l}_N$, the two-particle state with momenta $\pm\bar{\mathfrak{p}}$
is degenerate with the initial state; cf.~Ref.~\cite{Lellouch:2000pv}. This means that, for $\mathfrak{l} = \mathfrak{l}_N$, there is an allowed two-particle state in which the two daughter particles combined have exactly the same energy as the mother particle at rest. In Eq.~(\ref{eq:DlessFin}), this
corresponds to the terms with $n = \pm N$, which grow as $\mathfrak{t}^2$. We refer to the
$\mathfrak{l}_N$ as degenerate volumes.

\begin{figure}[htbp]
\centering
     \subfloat[][]{\includegraphics[scale=0.5]{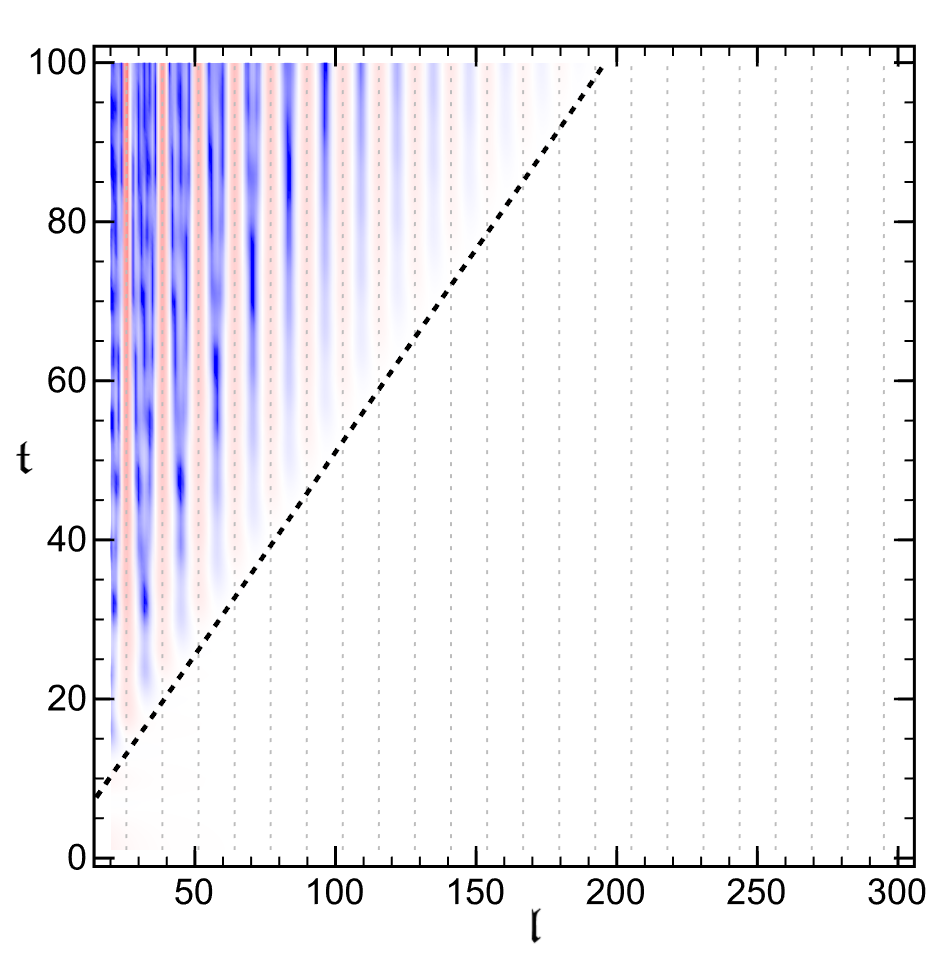}}
     \subfloat[][]{\includegraphics[scale=0.5]{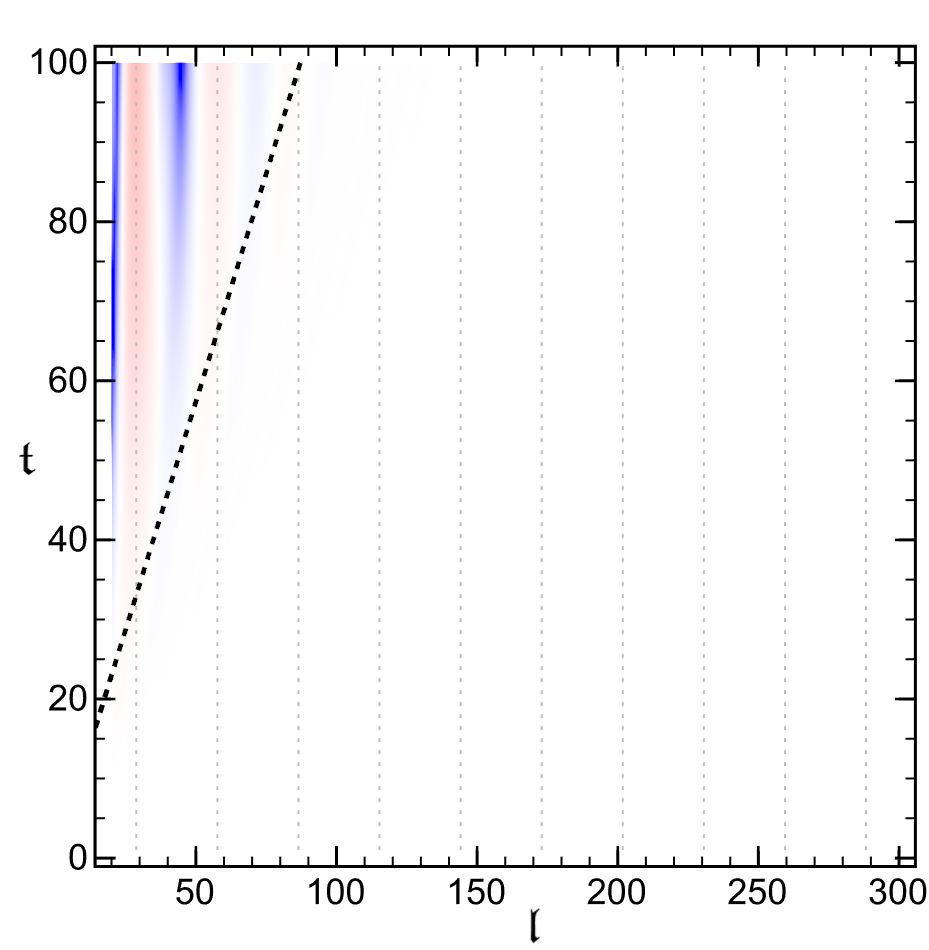}}
\caption{Plots depicting the behavior of $\log_{10}\left(P^\mathfrak{l}/P^\infty\right)$ for different times and finite volumes, and for (a): $\mathfrak{m}=0.10$ and (b): $\mathfrak{m}=0.45$; note that the coupling constant $\alpha$ is not relevant here, but the plots are only valid as long as the individual probabilities remain sufficiently small. Blue areas correspond to $P^\mathfrak{l}<P^\infty$, red ones to $P^\mathfrak{l}>P^\infty$, and white ones to $P^\mathfrak{l} \approx P^\infty$. The thick dashed line in each plot depicts the crossover scale ($\mathfrak{l}_c$) and the vertical thinner and dotted lines are degeneracy lines ($\mathfrak{l}_N$).} 
    \label{fig:cross}
\end{figure}
If each daughter particle has the momentum $\bar{\mathfrak{p}}$, then each has a speed $\mathfrak{v} = \bar{\mathfrak{p}}/(1/2)$, which means that the two particles meet again (cf.~Ref.~\cite{Cardy:2014rqa}) at a time $\mathfrak{t}$ if the ring has a circumference of 
\begin{eqnarray}\label{eq:crossover}
    \mathfrak{l}_c(\mathfrak{t}) 
    &:=& 2\mathfrak{v} \mathfrak{t} 
    = 4 \bar{\mathfrak{p}} \mathfrak{t} ~,
\end{eqnarray}
which we call the crossover scale. As we can see from Fig.~\ref{fig:cross}, this scale describes the transition from the finite volume behavior to that of an infinite system. For a particular time $\mathfrak{t}$, the finite volume scenario leads to the same behavior as the infinite volume case as long as $\mathfrak{l} \gg \mathfrak{l}_c$. As long as $\mathfrak{l} \lesssim \mathfrak{l}_c$, we can see that the probabilities $P^\mathfrak{l}$ and $P^\infty$ differ from each other noticeably, and along the degeneracy lines given by $\mathfrak{l}_N$, we find $P^\mathfrak{l} > P^\infty$. The latter can be explained by considering that, in the case of degeneracy, Eq.~(\ref{eq:DlessFin}) is, for $ \mathfrak{t} > \mathfrak{l}_N/4 \bar{\mathfrak{p}}$, dominated by the two summands corresponding to $\pm \bar{\mathfrak{p}}$, and the ratio of those two summands and the golden rule line of the infinite volume case gives $4 \bar{\mathfrak{p}} \mathfrak{t}/\mathfrak{l}_N$, so that approximately $P^\mathfrak{l} > P^\infty$. It should also be noted that, as expected, the crossover scale grows with $\mathfrak{l}$ and diverges as $\mathfrak{l}\to\infty$, which reflects $\lim_{\mathfrak{l}\to\infty} P^\mathfrak{l} = P^\infty$. 

Interestingly, we can relate the crossover scale to the Heisenberg time $\mathfrak{t}_H$ of our discrete two-particle spectrum, beyond which the golden rule ceases to apply in a finite system \cite{Zhang:2016nxa}. The Heisenberg time is given by $\mathfrak{t}_H = 2\pi/\Delta$ \cite{Cohen:2006fh}, where $\Delta$ is the difference between two neighboring energy levels of the considered system. Since $+n$ and $-n$ describe the same state, the energy levels in our daughter particle system are described by $N$. If we expand the energy difference between the levels $N+1$ and $N$ in the momentum around $\bar{\mathfrak{p}}$ and consider $2\pi/\mathfrak{l} \ll \bar{\mathfrak{p}}$, then we can linearize and find $\Delta \approx 4\pi \mathfrak{v}/\mathfrak{l}$. Consequently, we find
\begin{eqnarray}
    \mathfrak{t}_H &=& \frac{\mathfrak{l}}{2\mathfrak{v}}~.
\end{eqnarray}
Comparing with Eq.~(\ref{eq:crossover}), the crossover scale $\mathfrak{l}_c(\mathfrak{t})$ is exactly the circumference for which the Heisenberg time equals the elapsed time, $\mathfrak{t}_H = \mathfrak{t}$.


\section{Conclusions}
\label{sec:Conclusion}

It is well-known that boundary conditions can affect the spectra of
particles and fields. This fact was picked up by Ref.~\cite{Kading:2025azy}, in which it was used to study the decay $\phi \to \varphi^2$ for scalar particles $\phi$ and $\varphi$. In the present article, we revisited the decay $\phi \to \varphi^2$ and studied it in $1+1$ dimensions, which allowed us to circumvent several of the approximations made in Ref.~\cite{Kading:2025azy}. We employed a recently developed, path integral-based formalism for directly computing density matrices in quantum field theory \cite{Kading:2022hhc} to derive expressions for the probabilities of finding two $\varphi$-particles at the time $t$ under the condition that initially only one $\phi$-particle existed. Our calculations were restricted to the second order in the coupling constant $\alpha$, which corresponds to the tree-level. Subsequently, we rewrote these expressions in terms of dimensionless parameters by expressing everything in units of the mother particle's mass. We demonstrated that the expression for the infinite volume case produces the behavior of the probabilities at early times, i.e., Zeno phases, offsets from the golden rule lines, and decreasing oscillations. In addition, we discussed degenerate volumes of the finite volume case. A comparison between the infinite and finite volume probabilities showed that they can differ for some parameter regimes. In particular, we found a crossover scale that separates regimes for which the infinite and finite volume probabilities either differ or approximately agree. Finally, we related the crossover scale to the Heisenberg time of the two daughter particles, beyond which Fermi's golden rule is not applicable anymore in a finite system \cite{Zhang:2016nxa}. 

The present paper is a first step towards understanding the differences between systems in infinite and finite volumes with the methods from Refs.~\cite{Kading:2022jjl,Kading:2022hhc}. Natural next steps would, for example, entail going beyond tree level or a more detailed, careful and less approximative study of the ideas presented in Ref.~\cite{Kading:2025azy}. It might also be of interest to study how the situation changes in mixed scenarios, i.e., if one particle species is confined to a finite volume, while the other moves freely in infinite space.


\begin{acknowledgments}
\noindent
The author is grateful to C.~Briddon and M.~Pitschmann for valuable discussions. In addition, the author would like to thank one of the anonymous referees of Ref.~\cite{Kading:2025azy}, whose suggestion motivated this study. This research was funded in whole or in part by the Austrian Science Fund (FWF) [10.55776/PAT8564023]. 
For open access purposes, the author has applied a CC BY public copyright license to any author accepted manuscript version arising from this submission. The author acknowledges the use of Claude Opus 5.5 and Claude Opus 5.6 (Anthropic) as search and discussion tools, as well as for assisting with the Mathematica codes, verifying results and proofreading. All content was manually reviewed and edited by the author, who takes full responsibility for the final publication.
\end{acknowledgments}


\bibliography{Bib}
\bibliographystyle{JHEP}

\end{document}